\pdfoutput=1
\documentclass[preprint,12pt,nopreprintline]{elsarticle}

\usepackage{amsmath,amsfonts,amssymb}
\usepackage{graphicx}
\usepackage{multirow}
\usepackage[colorlinks=true, allcolors=blue]{hyperref}

\begin{document}

\begin{frontmatter}

\title{Zero-shot spectral unmixing of mixtures with unknown constituents by a hypernetwork autoencoder}

\author{Martin Hohmann}
\ead{Martin.Hohmann@FAU.de}

\address{Institute of Photonic Technologies (LPT), Friedrich-Alexander-Universit\"at Erlangen-N\"urnberg (FAU), Konrad-Zuse-Stra\ss e~3/5, 91052 Erlangen, Germany}

\begin{abstract}
Neural network autoencoders can decompose measured spectra of multi-constituent samples into pure-component spectra (endmembers) and their abundances without concentration labels. In all such architectures, however, the decoder weights that encode the constituent spectra are static parameters fixed at training time: the trained model is bound to the constituents present in its training data, and any new sample composition requires complete retraining. This work introduces an amortized spectral unmixing framework in which the network generates its own decoder weights from the input data at inference time. A cross-attention hypernetwork receives a set of $N$ mixed spectra with unknown composition and outputs $K$ endmember spectra together with an $N \times K$ concentration matrix; the decoder itself is a parameter-free linear mixture operation $\hat{x}_i = \sum_k c_{ik}\, s_k$. Trained episodically in a meta-learning regime on synthetic mixtures drawn from a morphologically diverse library of 1050 absorbers, spanning single narrow lines, structured multi-peak spectra, broad featureless bands, and composite spectra with baseline contributions, the model learns the process of unmixing rather than specific spectra. On held-out absorbers never seen during training, it achieves a 100\,\% endmember match rate, a mean spectral similarity of 0.97 to the ground-truth endmembers, and a reconstruction mean squared error of approximately $9 \times 10^{-4}$, matching its in-distribution performance and demonstrating zero-shot generalisation to unknown constituents. Measured against multivariate curve resolution with alternating least squares, the established per-dataset solver for this decomposition, the amortized model identifies every constituent equally reliably and recovers the endmember spectra to within three percent of the classical result, while assigning less accurate abundances; appending an exact abundance fit to the generated spectra halves the reconstruction error but leaves the abundance accuracy unchanged, which locates the deficit in the fidelity of the generated endmembers rather than in the learned abundance estimator, and it is the price of replacing a per-dataset optimisation, which requires initialisation, iteration to convergence and several restarts to be reliable, by a single deterministic forward pass. An ablation against an otherwise identical architecture with an analytical least-squares concentration solver shows that the learned concentration head improves endmember refinement by roughly two orders of magnitude. Supervision experiments further establish that a permanent endmember anchor loss is essential rather than a removable training aid: the reconstruction objective alone admits trivial solutions with semantically meaningless endmembers, a finding with direct implications for the deployment of unmixing networks on real data without ground-truth endmembers.
\end{abstract}


\end{frontmatter}

\section{Introduction}

The non-destructive quantitative characterisation of turbid, optically scattering materials is a central analytical challenge in biomedical diagnostics~\cite{Messung_OP}, pharmaceutical development, and food quality control. The measured diffuse reflectance or transmittance spectrum of such a sample is a non-linear, inseparable mixture of the absorption and scattering contributions of every constituent present, so that direct quantitative interpretation is intractable without a physical model of light transport. The established route recovers the spectrally resolved absorption coefficient~$\mu_a(\lambda)$ and reduced scattering coefficient~$\mu_s'(\lambda)$ from integrating sphere measurements via inverse Monte Carlo simulations~(IMCS)~\cite{integration_sphere_precise1,integration_sphere_precise2}, a pipeline that is physically rigorous but computationally intensive and delivers only bulk, constituent-averaged optical properties.

Neural networks~(NNs) have emerged as fast surrogates for this inversion. The approach was pioneered by Farrell et al.~\cite{farrell1992use}, who showed that a NN trained on spatially resolved diffuse reflectance recovers $\mu_a$ and $\mu_s'$ without explicit analytical inversion. The principle was extended to the sub-diffusive regime of spatially resolved reflectance, where the diffusion approximation breaks down~\cite{ivancivc2018efficient}, and to Monte Carlo simulated training data covering a broad parameter range~\cite{hokr2021machine}. The IMCS step of double-integrating-sphere measurements has likewise been replaced by an NN~\cite{nishimura2021determination}. For thin ex vivo tissue a cascade forward network was applied~\cite{chen2023real}. Finally, Ni et al.~\cite{ni2024reconstruction} showed that the collimated transmission channel of an integrating sphere setup can be omitted entirely when an NN performs the inversion at the price of measuring two identical samples with different thickness. Across all these geometries, the NN regressors are several orders of magnitude faster than IMCS at comparable accuracy, yet they inherit the fundamental limitation of the conventional pipeline: they output aggregate optical properties without resolving the individual chemical constituents that generate them. Constituent-level information requires the framework of spectral unmixing, the decomposition of an observed spectrum into pure-component spectra~(endmembers) and their abundances. 

This issue was solved by Palsson et al.\ \cite{palsson2018hyperspectral} by establishing NN autoencoders as a fully data-driven route to this decomposition, with the endmembers emerging as the weights of a linear decoder and no a priori spectral knowledge required; a broader overview of such interpretable unmixing models in hyperspectral imaging was given by Hong et al.~\cite{hong2021interpretable}. This method was also recently transferred to Raman spectroscopy, using physics-constrained decoders to enforce non-negativity and abundance constraints~\cite{georgiev2024hyperspectral}, and transformer models have been applied to the related task of quantifying the components of Raman mixtures~\cite{koyun2024ramanformer}. Pre-training on spectra simulated from a reference library stabilises sparse unmixing networks, but each new dataset still requires fine-tuning on the target data~\cite{wang2025pretraining}. Neural networks have also assisted multivariate curve resolution of chromatographic data without retraining for unknown compounds; there, they predict component numbers and elution regions, while the decomposition itself remains a curve resolution step~\cite{fan2022deepresolution2}. A simulation-driven Raman network recovers components directly from raw spectra, yet it is anchored to a fixed reference library and loses accuracy when the target library changes~\cite{li2026simulation}. Our group demonstrated a physics-constrained mixed autoencoder that recovers the spectral optical properties of each absorber and scatterer from integrating sphere measurements without prior knowledge of the constituents despite the required inversion from the measured transmission and reflection to the optical properties~\cite{ni24,ni2025automated}.

Building on this paradigm, the Bin Latent Transformer~(BiLT) autoencoder, inspired by the Byte Latent Transformer~\cite{pagnoni2024byte}, replaced the dense encoder of the mixed autoencoder with a cross-attention scanner, thereby adding intrinsic local shift invariance and removing the dependence on instrument-specific wavelength calibration~\cite{hohmann2026bilt}. These architectures dismantle two long-standing calibration barriers of analytical spectroscopy of turbid media: the need for concentration labels and the need for instrument-specific recalibration, a goal shared by the broader effort towards calibration-invariant spectroscopy through deep learning~\cite{chatzidakis2019calibration}.

As successful as this line of development is, it leaves one fundamental restriction untouched. In BiLT as well as all other solutions the constituent spectra live in the decoder weights, and these weights are static parameters: they are learned during training and frozen thereafter. The trained network is therefore bound to the specific constituents represented in its training data; a model trained on intralipid phantoms with red and black ink knows red and black ink, and nothing else. Confronted with a sample containing an absorber it has never seen, the model cannot adapt, and the entire network must be retrained on new data, which reinstates exactly the kind of sample-specific calibration effort that the framework set out to eliminate. What is actually desired is a network that does not learn its decoder weights during training at all, but derives them from the input data itself at inference time. In other words, the network should generate its own decoder-weights.

This is the defining idea of a hypernetwork: a network that produces the parameters of another network~\cite{ha2016hypernetworks}. Applied to spectral unmixing, the hypernetwork observes a set of mixed spectra and emits the endmember spectra and their concentration in each input spectrum. Because the endmembers are regenerated for every new set of measurements, the model is no longer tied to any fixed constituent library. What the network learns during training is not a particular set of spectra but the procedure of unmixing itself. This is a form of amortized inference~\cite{gershman2014amortized,kingma2013auto}: instead of solving a separate optimisation problem for every new sample, as the conventional fit-per-measurement pipeline does, the cost of this per-sample optimisation is paid once during training, and each new set of spectra is then unmixed in a single forward pass of the network. Training accordingly follows an episodic meta-learning protocol: in each episode the network receives mixtures of randomly drawn, previously unseen absorbers and must recover their endmembers and concentrations, so that generalisation to novel constituents is the explicit training objective rather than an incidental property. Since the input is an unordered set of spectra whose joint statistics carry the unmixing information, the architecture builds on permutation-equivariant set processing~\cite{zaheer2017deep,lee2019set} with cross-attention extracting the endmembers from the encoded set. Viewed in these terms, the model is closely related to neural processes, a family of meta-learning models that map an unordered context set of observations to task-adapted predictions through permutation-invariant set functions and are naturally instantiated with attention~\cite{garnelo2018conditional,garnelo2018neural,nguyen2022transformer}; the decoder weights that a classical hypernetwork~\cite{ha2016hypernetworks} would emit are here the endmember spectra of a parameter-free linear decoder, and the unmixing of a new set of spectra in a single forward pass is an instance of in-context inference, in which a task-specific solution is produced without any gradient update at test time.

Generalisation across constituents has been pursued before, but along routes that stop short of the amortized regime adopted here. Endmember-guided networks such as EGU-Net inject spectral guidance from pure or near-pure signatures to constrain an unmixing network~\cite{hong2022egunet}, yet the endmembers remain parameters tied to the scene on which the network is trained, so that a new set of constituents requires retraining rather than a single inference pass. The framework introduced here differs on both counts: it recovers constituents of fundamentally different spectral morphology than any seen in training, and it does so zero-shot, in a single forward pass, with no adaptation samples and no gradient steps at inference time.

In this work, an amortized spectral unmixing framework based on this hypernetwork principle is introduced. A shared convolutional spectrum encoder embeds each of the $N$ input spectra, a stack of set self-attention blocks lets the spectra exchange information, a cross-attention unmixer with $K$ learnable queries extracts $K$ candidate endmember spectra directly as attention-weighted combinations of the raw input spectra, and a learned concentration head assigns an $N \times K$ concentration matrix; the reconstruction $\hat{x}_i = \sum_k c_{ik}\, s_k$ is a parameter-free linear mixture. Trained episodically on synthetic mixtures from a morphologically diverse library of 1050 absorbers, ranging from single narrow lines over structured multi-peak spectra to broad featureless bands, the model generalises zero-shot to absorbers never seen during training, achieving a 100\,\% endmember match rate and a mean spectral similarity of 0.97. Beyond the architecture itself, three systematic findings are reported that are of general relevance for learned unmixing: first, a learned concentration head outperforms an analytical least-squares solver embedded in the same architecture by roughly two orders of magnitude in endmember refinement; second, a permanent endmember anchor loss is shown to be essential rather than a removable training aid, which defines the supervision boundary conditions for any future application to real measurements; third, a comparison against multivariate curve resolution with alternating least squares quantifies what amortization costs, namely a residual loss of endmember fidelity that propagates into the abundances, and what it removes, namely the initialisation dependence that forces the classical solver to be restarted several times before its abundances become reliable.

\section{Methods}

\subsection{Synthetic data generation and episodic training protocol}

\begin{figure}[!htb]
    \centering
    \includegraphics[width=0.99\textwidth]{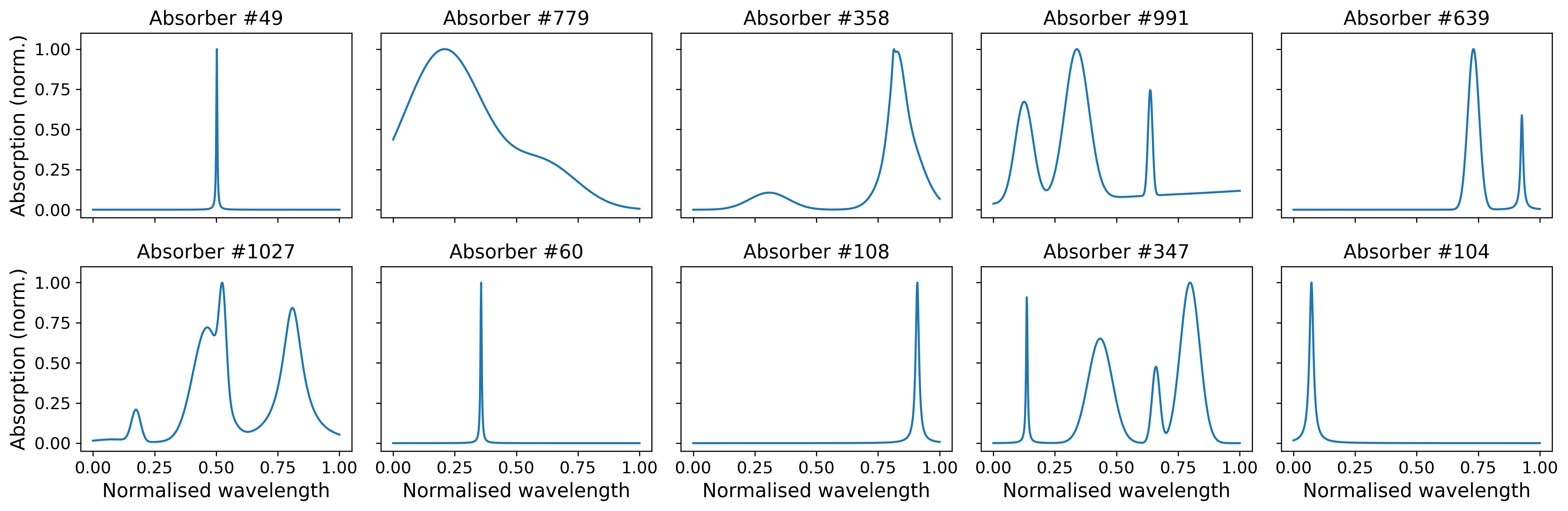}
    \caption{Ten randomly selected spectra from the synthetic absorber library, illustrating its morphological diversity: single narrow Lorentzian lines (\#49, \#60, \#104, \#108), a broad Gaussian absorbers (\#779), structured multi-peak spectra (\#358, \#639, \#347), and complex spectra with baseline contributions (\#991, \#1027). All spectra are normalised to a maximum of one on a normalised wavelength axis.}
    \label{im_absorber_examples}
\end{figure}

Training data are generated synthetically. A library of 1050 absorber spectra (600 spectral points each, on a normalised wavelength axis) is constructed from randomised combinations of Lorentzian and Gaussian peaks in four groups: approximately 15\,\% single narrow Lorentzian peaks (relative width 0.002 to 0.01), 50\,\% multi-peak spectra with two to five peaks of mixed Lorentzian and Gaussian character, 20\,\% broad Gaussian features, and 15\,\% complex spectra combining a slowly varying baseline with several peaks. The four groups are chosen deliberately to span the spectral morphologies encountered across spectroscopic modalities rather than any single chemical system: isolated narrow lines as in Raman or atomic emission spectroscopy, structured multi-band shapes as in haemoglobin derivatives and organic dyes, broad and nearly featureless absorbers as in melanin or broadband inks, and composite spectra with baseline contributions. The model is therefore never asked to interpolate within one absorber family; already during training, every episode confronts it with mixtures of fundamentally different spectral shapes. Each spectrum is normalised to a maximum of one. The library is split randomly into a training pool of 980 absorbers and a held-out test pool of 70 absorbers, which consequently contains all four morphology groups, so that all zero-shot evaluations use absorbers never seen during training. Figure~\ref{im_absorber_examples} shows ten randomly selected library spectra.

The number of components is held fixed at $K = 4$ throughout this study. This is a deliberate scoping choice. Estimating how many constituents are present is a distinct sub-problem of unmixing, classically handled by separate model-order selection criteria, and entangling it with the question studied here would obscure the central result. Lifting the restriction to a globally fixed $K$, so that the number of constituents is itself inferred from the data, is a separate extension discussed as future work.

Each training episode consists of $N = 75$ mixed spectra formed as linear combinations of these $K = 4$ absorbers, drawn at random without replacement from the training pool. For each mixture, the concentration vector is drawn with equal probability either from a Dirichlet distribution with random concentration parameters (sum-to-one mixtures) or as free coefficients sampled uniformly from $[0, 1]$ with random sparsification, in which each component is zeroed with 30\,\% probability; together these cover closed, open, and sparse mixing scenarios. The branch is chosen independently for each of the $N$ mixtures, and the Dirichlet branch always assigns a non-zero weight to every component, so each absorber is present in roughly $N/2 + 0.7\,(N/2) \approx 0.85\,N$ of the spectra of an episode, about 64 of the 75. The zeroing therefore acts only at the level of individual mixtures: every endmember still appears in the majority of the spectra of every episode, so that the sparsification never deprives an endmember of the spectral support required to recover it, while still teaching the concentration head to assign exact zeros where a constituent is absent. Additive Gaussian noise with standard deviation $2 \times 10^{-3}$ is applied to the mixtures, which are then clipped to non-negative values. Episodes are generated on the fly (2048 episodes per epoch), so the model never sees the same mixture twice during training.

\subsection{Network architecture}

The architecture maps a set of $N$ mixed spectra to $K$ endmember spectra and an $N \times K$ concentration matrix in a single forward pass. It consists of five stages, summarised in table~\ref{tab_layers_nn}. The model dimension is $d_\mathrm{model} = 96$ throughout, and all attention blocks use four heads. Because every stage operates either independently per spectrum or through permutation-equivariant set attention, the architecture accepts an arbitrary number of input spectra $N$ at inference time.
\begin{table*}[!htb]
	\centering
	\footnotesize\setlength{\tabcolsep}{2pt}
	\begin{tabular}{|c|p{4.6cm}|p{4.6cm}|c|}
		\hline
		Stage & Type & Parameters & Activation \\
		\hline
		\multicolumn{4}{|c|}{\textit{Shared spectrum encoder (applied per spectrum)}} \\
		\hline
		1 & Positional embedding & learnable, $(600 \times 1)$, additive & -- \\
		2 & Conv1D & filters = 64, kernel size = 15 & gelu \\
		3 & MaxPooling1D & pool size = 5 ($600 \to 120$) & -- \\
		4 & Conv1D & filters = 128, kernel size = 7 & gelu \\
		5 & MaxPooling1D & pool size = 3 ($120 \to 40$) & -- \\
		6 & Conv1D & filters = 96, kernel size = 5 & gelu \\
		7 & Attention pooling & 1 learnable query, 4 heads; $40 \to 1$ & -- \\
		\hline
		\multicolumn{4}{|c|}{\textit{Set self-attention ($\times 4$)}} \\
		\hline
		8 & Self-attention (+ residual, LN) & 4 heads, key dim = 24 & -- \\
		9 & FFN (+ residual, LN) & $96 \to 192 \to 96$ & gelu \\
		\hline
		\multicolumn{4}{|c|}{\textit{Cross-attention unmixer}} \\
		\hline
		10 & Endmember queries & $4 \times 96$, learnable + orthogonal per-slot offset & -- \\
		11 & Cross-attention & softmax over spectra axis; learnable temperature (init 0.1) & -- \\
		12 & GRU update + MLP (+ residual) & 1 iteration; MLP $96 \to 192 \to 96$ & gelu \\
		13 & Endmember readout & attention weights applied to raw spectra; ReLU, max-normalisation & relu \\
		\hline
		\multicolumn{4}{|c|}{\textit{Concentration head}} \\
		\hline
		14 & Projections & feature and slot projection to 96 (no bias) & -- \\
		15 & Pairwise MLP & concat $[f, s, f \odot s] \to 64 \to 1$ & gelu / softplus \\
		\hline
		\multicolumn{4}{|c|}{\textit{Decoder}} \\
		\hline
		16 & Linear mixture & $\hat{x}_i = \sum_k c_{ik}\, s_k$, \textbf{no trainable parameters} & -- \\
		\hline
	\end{tabular}
	\caption{Stages and parameters of the amortized unmixing hypernetwork ($d_\mathrm{model} = 96$, 607\,098 trainable parameters in total). The decoder weights, namely the $K$ endmember spectra, are generated by stages 10 to 13 from the input data at inference time; the decoder itself is parameter-free. LN denotes layer normalisation.
	}
	\label{tab_layers_nn}
\end{table*}

\textbf{Shared spectrum encoder.} The first stage encodes each of the $N$ spectra individually, with no information passing between spectra at this point; the cross-spectrum exchange on which the unmixing actually relies is deferred to the next stage. The same encoder weights are applied to every spectrum, in direct analogy to a convolution that reuses one shared kernel across all positions of its input. Equivalently, the shared encoder can be viewed as a convolution along the sample axis: just as the one-dimensional convolutions inside it slide one kernel across the wavelength axis of a single spectrum, the encoder as a whole applies one shared operator across the set of spectra, one spectrum at a time. Within this per-spectrum encoder, a learnable additive positional embedding (one scalar per spectral position) first injects wavelength information into the input channel. Three one-dimensional convolutional layers (64 filters with kernel size 15, 128 filters with kernel size 7, and $d_\mathrm{model}$ filters with kernel size 5, all with GELU activation) interleaved with two max-pooling stages (pool sizes 5 and 3) reduce the spectrum from 600 points to a feature map of 40 positions. Instead of global average pooling, a learned attention-pooling query aggregates this feature map into a single $d_\mathrm{model}$-dimensional embedding per spectrum, preserving the ability to weight informative spectral regions. Because the same weights act on every spectrum, the set of embeddings is permutation equivariant: reordering the input spectra reorders their embeddings identically and changes nothing else.

\textbf{Set self-attention.} Four multi-head self-attention blocks over the $N$ embeddings, each with a residual feed-forward sublayer, let the spectra exchange information; this is the permutation-equivariant set-processing component of the architecture~\cite{zaheer2017deep,lee2019set}. Unmixing is a property of the set, not of any individual spectrum: the covariation of spectral features across samples with different compositions is what identifies the endmembers.

\textbf{Cross-attention unmixer.} $K = 4$ learnable query vectors attend over the encoded set. Each query is augmented by a per-slot offset with orthogonal initialisation, which breaks the permutation symmetry between slots architecturally, and the attention logits are sharpened by a learnable temperature (initialised at 0.1). The attention softmax is taken over the spectra axis rather than over the queries, so that each query aggregates evidence from all samples instead of competing for them; this design choice replaces an earlier SlotAttention~\cite{locatello2020object} variant whose competitive normalisation proved unsuited to the mixing problem (section~\ref{sec_discussion}). A single refinement iteration (gated recurrent unit update followed by a residual multi-layer perceptron) updates the queries; deliberately, no further iterations are applied, because repeated updates against the same keys homogenise the queries (section~\ref{sec_discussion}). The final attention weights are applied not to the encoded features but to the \emph{raw} input spectra: each generated endmember $s_k$ ($k = 1, \dots, K$) is an attention-weighted combination of the measured input spectra $x_i$ ($i = 1, \dots, N$), $s_k = \sum_i a_{ki}\, x_i$, with $a_{ki}$ the attention weight of spectrum $i$ for slot $k$. This is the natural parametrisation under the linear mixing model, where the matrix of attention weights plays the role of an approximate pseudo-inverse of the concentration matrix. The resulting endmembers are rectified and normalised to a maximum of one, which removes the scaling ambiguity between endmembers and concentrations. These generated spectra constitute the decoder weights.

\textbf{Concentration head.} A learned head maps every pair of an encoded spectrum and a refined query to a scalar concentration: both are linearly projected, concatenated together with their element-wise product, and passed through a multi-layer perceptron with softplus output, yielding a non-negative $N \times K$ concentration matrix $C$ with entries $c_{ik}$, the abundance of endmember $k$ in spectrum $i$. A natural alternative, solving the least-squares problem $\min_C \lVert X - C S \rVert^2$ analytically inside the network, is evaluated as an ablation in section~\ref{sec_ls_ablation}.

\textbf{Parameter-free linear decoder.} The reconstruction is the linear mixture $\hat{x}_i = \sum_{k} c_{ik}\, s_k$. The decoder contains no trainable parameters; all spectral knowledge resides in the generated endmembers.

\subsection{Loss functions and supervision}

The training loss combines exactly two terms, a reconstruction loss and an endmember anchor loss,
\begin{equation}
    \mathcal{L} = w_\mathrm{recon}\, \underbrace{\mathbb{E}\,\lVert x_i - \hat{x}_i \rVert^2}_{\mathcal{L}_\mathrm{recon}} + \lambda_\mathrm{em}\, \underbrace{\mathbb{E}\,\lVert s_k - s_k^\mathrm{true} \rVert^2}_{\mathcal{L}_\mathrm{em}},
    \label{eq_loss}
\end{equation}
where $x_i$, $\hat{x}_i$ and $s_k$ are the input spectrum, its parameter-free reconstruction, and the generated endmember as defined above, and $s_k^\mathrm{true}$ is the ground-truth absorber spectrum assigned to slot $k$ (the assignment is defined below). The expectation $\mathbb{E}$ denotes the average over the $N$ mixtures in $\mathcal{L}_\mathrm{recon}$, over the $K$ slots in $\mathcal{L}_\mathrm{em}$, and over the episodes in the batch. The scalars $w_\mathrm{recon}$ and $\lambda_\mathrm{em}$ weight the two terms and follow the warm-up schedule given below. The anchor term $\mathcal{L}_\mathrm{em}$ thus compares the generated endmembers to the ground-truth absorber spectra of the episode, which are available because the training data are synthetic.

The assignment between generated and true endmembers uses sorted matching: the true endmembers of each episode are ordered by their spectral centroid (centre of mass along the wavelength axis) and matched to the queries in this canonical order, so that slot~$k$ is always supervised towards the $k$-th bluest constituent. This breaks the permutation symmetry of the $K$ slots deterministically, which greedy matching cannot do: under greedy assignment, identically initialised slots receive symmetric gradients averaged over episodes and collapse towards the mean of all endmembers.

The two weights follow a short warm-up schedule and are constant for the remainder of training: $\lambda_\mathrm{em}$ is ramped down linearly from 20 to 1 over the first 200 epochs and held at 1 thereafter, and $w_\mathrm{recon}$ is ramped up linearly from 1 to 9 between epochs 50 and 200 and held at 9 thereafter. The initially dominant anchor pulls the slots onto distinct, semantically meaningful spectra before the reconstruction pressure takes over.

A central methodological result of this work concerns the role of $\mathcal{L}_\mathrm{em}$ after the warm-up. The intuitive expectation, that the anchor acts as a training aid which can be ramped down to zero once the model has learned to unmix, is empirically wrong: a permanently active anchor outperforms every ramp-down-to-zero variant tested (section~\ref{sec_supervision}). The reconstruction objective alone admits trivial solutions with noisy, semantically meaningless endmembers, and sorted matching breaks symmetry but exerts no pressure on spectral quality. Consistent with this, a systematic ablation of auxiliary loss terms showed that every additional term either degraded the results or had no effect, as summarised in table~\ref{tab_loss_ablation}; the final model uses the bare two-term loss of equation~\eqref{eq_loss}.

\begin{table*}[!htb]
    \centering
    \footnotesize
    \begin{tabular}{|p{4.2cm}|p{9.2cm}|}
        \hline
        Ablated auxiliary loss & Finding \\
        \hline
        Endmember diversity (cosine) & Zero gradient at identical vectors, hence ineffective exactly where it is needed; with large weight ($>5$) the network learns distinguishable but incorrect endmembers. Diversity settles at a healthy level without any penalty. \\
        Concentration sparsity (L1) & No measurable benefit; concentrations develop cleanly without it (per-slot $R^2$ up to 0.996). \\
        Endmember smoothness (low-pass) & The narrowest Lorentzian features of the data (relative width 0.002 to 0.012) are narrower than any useful smoothing kernel; the penalty suppresses genuine peaks instead of noise. \\
        Anti-flatness (hinge on slope and dynamic range) & Redundant once the endmember anchor is active. \\
        \hline
    \end{tabular}
    \caption{Auxiliary loss terms evaluated and removed. Every tested addition to the two-term loss of equation~\eqref{eq_loss} either degraded the results or had no effect.}
    \label{tab_loss_ablation}
\end{table*}

\subsection{Training procedure}
\label{sec_training}

All computations were performed in Python using TensorFlow~\cite{tensorflow2015_whitepaper}. The analysis code, covering data generation, network training, the MCR-ALS baseline and the figures, was written by the author with the AI coding assistant Claude Code (Anthropic), using the models Claude Opus~4.5 to~5.5 in the course of 2026; code and data are available as stated under Data availability. The model is trained with the Adam optimiser~\cite{kingma2014adam} (global gradient clip norm 0.75, batch size 32 episodes) under a cosine learning rate decay from $4 \times 10^{-4}$ to 2\,\% of the initial value over the full schedule of up to 10\,000 epochs, with 2048 episodes (64 optimiser steps) per epoch. The training schedule is summarised in table~\ref{tab_training}.

Because episodic training produces strong epoch-to-epoch variance in the loss (roughly 10\,\% for the training endmember loss and 40\,\% for its validation counterpart), early stopping operates on a window-averaged (window 50 epochs) sum of training and validation total loss, starting after the warm-up phases (epoch 1000) with a patience of 900 epochs, and restores the best smoothed checkpoint. A conventional early-stopping criterion on the raw loss either terminates long cosine schedules prematurely or restores weights from a noise peak. An optional exponential moving average over the model weights (decay 0.99) was evaluated as an alternative smoothing mechanism but provided no additional benefit (section~\ref{sec_results_zero_shot}).

Training the released model took 11 hours on a single NVIDIA GeForce RTX 3090 graphics processor, with the episode generation distributed over eight worker processes of an Intel Core i7-6850K host; the generation of training episodes, not the gradient computation, is the limiting stage of this pipeline. Inference figures reported below refer to the same graphics processor, whereas the MCR-ALS baseline runs on the host processor, which suits its alternating least-squares iterations: these are strictly sequential, and the non-negative least-squares sub-problems within each half-step are active-set solves whose data-dependent branching does not map efficiently onto a graphics processor. A continuation run of 2000 further epochs, starting from the final learning rate and decaying by another order of magnitude, changed no metric beyond the episode-to-episode spread, which confirms that the schedule of 10\,000 epochs is sufficient for convergence.

\begin{table*}[!htb]
    \centering
    \footnotesize\setlength{\tabcolsep}{3pt}
    \begin{tabular}{|l|c|p{4.6cm}|p{3.2cm}|}
        \hline
        Phase & Epochs & Loss weights & Learning rate \\
        \hline
        1 (Anchor warm-up) & 0--200 & $\lambda_\mathrm{em}$: lin.\ $20 \to 1$; $w_\mathrm{recon}$: 1 (to ep.\ 50), then lin.\ $1 \to 9$ & \multirow{2}{*}{\parbox{3.2cm}{Cosine decay\\ $4 \times 10^{-4} \to 8 \times 10^{-6}$\\ over the full schedule}} \\
        2 (Main training) & 200--10\,000 & constant: $w_\mathrm{recon} = 9$, $\lambda_\mathrm{em} = 1$ & \\
        \hline
    \end{tabular}
    \caption{Training schedule. Smoothed early stopping (window 50, patience 900) monitors the summed train and validation loss from epoch 1000 onwards. All phases use the Adam optimiser with global gradient clip norm 0.75 and a batch size of 32 episodes.}
    \label{tab_training}
\end{table*}

\subsection{Evaluation metrics}

For evaluation, each generated endmember is assigned to a ground-truth absorber by greedy matching that maximises a combined similarity score. This score is the geometric mean of two quantities computed between the max-normalised spectra: their cosine similarity, which rewards the correct spectral shape, and the term $1/(1 + 10 \cdot \mathrm{MSE})$, which grows as the point-wise error shrinks and so rewards agreement in fine detail. A pair counts as a match when the score exceeds 0.4, which requires both shape and detail to agree. Performance is quantified by three metrics: the endmember match rate (fraction of true endmembers recovered), the mean combined similarity of the matched pairs, and the reconstruction mean squared error. All evaluation episodes, including those of the comparison with MCR-ALS, use $N = 50$ mixtures instead of the 75 seen during training, and a noise level of $10^{-2}$, five times higher than during training. The set-based architecture accepts any $N$ without modification. The smaller set is a conservative choice: in a sweep over 40 zero-shot episodes, the spectral similarity rises from 0.97 at $N = 50$ to 0.985 at $N = 75$. All results are reported both in-distribution (episodes drawn from the training absorber pool) and zero-shot (episodes composed exclusively of the 70 held-out test absorbers), averaged over 20 episodes each.

\subsection{Classical baseline: MCR-ALS}
\label{sec_mcr_methods}

The amortized model is measured against multivariate curve resolution with alternating least squares~(MCR-ALS), the established route to exactly the decomposition studied here: a bilinear factorisation $X = CS$ of a set of mixed spectra into concentration and spectral factors under soft physical constraints, solved by alternating two constrained least-squares problems until the residual stops improving~\cite{jaumot2005graphical}, and long established as the reference method for mixture analysis in analytical chemistry~\cite{dejuan2006multivariate}, with a development now spanning five decades~\cite{dejuan2021multivariate}. Both factors are constrained to be non-negative, each subproblem being a non-negative least-squares solve~\cite{lawson1995solving}, and the recovered spectra are normalised to a maximum of one after every iteration, which resolves the same scaling ambiguity between the two factors that the network resolves inside its forward pass and places the concentrations of both methods on the scale of the ground truth. Closure, the constraint that the concentrations of each mixture sum to one, is deliberately not imposed: half of the mixtures in every episode are drawn from the free and sparsified branch and are therefore not closed, so the constraint would be wrong for half of the data. Iteration starts from a pure-variable estimate obtained by self-modelling mixture analysis, which identifies the spectral channels least affected by overlap and uses them as a first guess of the underlying profiles without requiring reference spectra~\cite{windig1991interactive}. In the implementation used here, channel purity is scored by the ratio of standard deviation to mean intensity, damped by a noise offset, and every selection after the first is weighted by the determinant of the correlation submatrix of the channels already chosen, so that a channel repeating information already captured cannot be selected again.

Because alternating least squares converges to a local optimum that depends on where it starts, the baseline is run from five starting points per episode: pure spectral channels and pure mixtures as detected by the above criterion, and three further starts from randomly drawn mixtures. The solution that is kept is the one with the lowest lack of fit, so that the selection uses only the residual, a quantity available to any practitioner, and never the ground-truth spectra. Both methods are given the true number of components $K = 4$, so neither is charged with model-order selection, and the baseline is evaluated on the same episodes with the same matching procedure and the same metrics as the network (section~\ref{sec_training}), which makes the two sets of numbers directly comparable. Iteration stops when the relative change of the lack of fit falls below $10^{-6}$ or after 500 iterations; every episode reported below converged under this criterion, and no component collapsed to zero.

\section{Results and discussion}

\subsection{Training convergence}

\begin{figure}[!htb]
    \centering
    \includegraphics[width=0.99\textwidth]{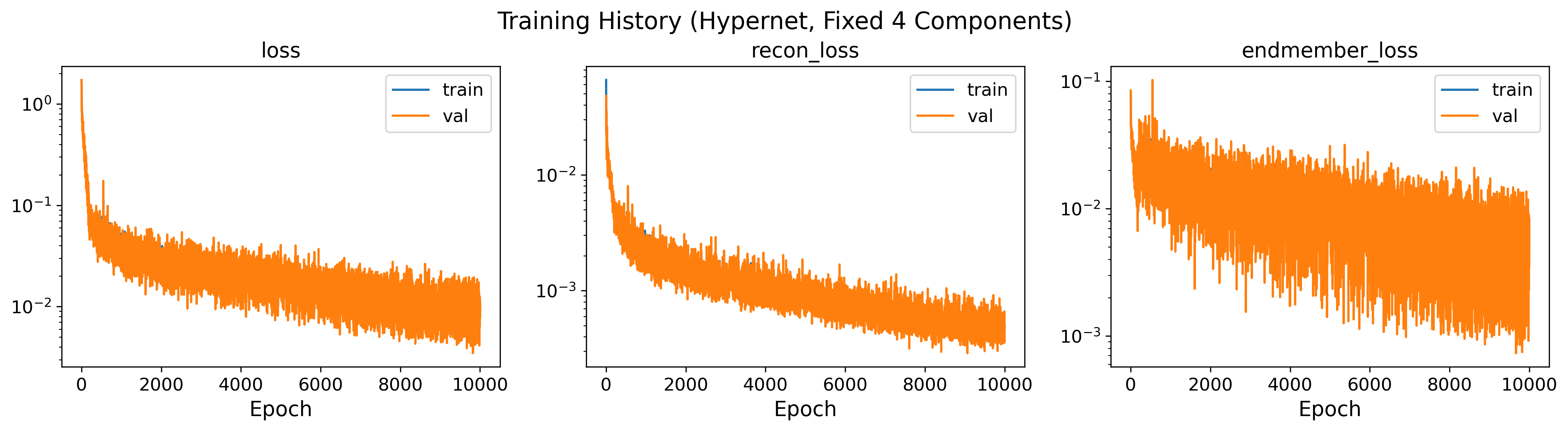}
    \caption{Training history of the amortized unmixing hypernetwork over the full schedule of 10\,000 epochs: total loss (left), reconstruction loss (centre), and endmember anchor loss (right) for training and validation episodes on a logarithmic scale. The training and validation curves overlap almost completely throughout, evidence that the episodic protocol does not overfit. The endmember anchor loss shows the larger episode-to-episode variance expected from the random draw of absorbers per episode.}
    \label{im_training}
\end{figure}

Figure~\ref{im_training} shows the training history of the final configuration. Both losses decrease throughout the full schedule of 10\,000 epochs; the training and validation curves remain almost indistinguishable, and neither loss has fully plateaued at the end, so the smoothed early-stopping criterion does not trigger a premature stop. After the anchor warm-up the reconstruction loss converges to approximately $3 \times 10^{-4}$ on the training episodes, while the endmember anchor loss reaches the low $10^{-3}$ range, the latter with the high episode-to-episode variance characteristic of the random episodic sampling.

\subsection{Zero-shot unmixing performance}\label{sec_results_zero_shot}

\begin{figure}[!htb]
    \centering
    \includegraphics[width=0.80\textwidth]{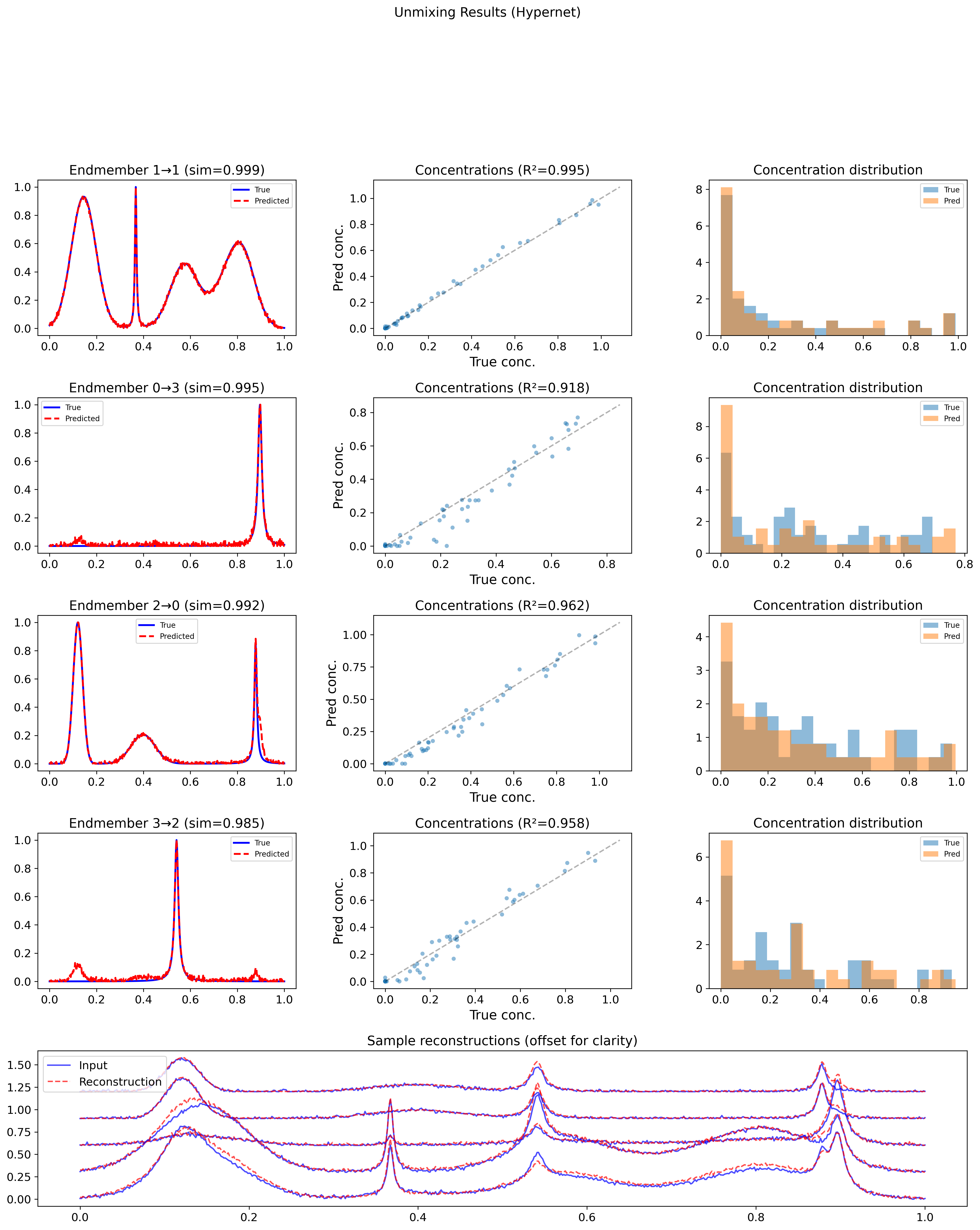}
    \caption{Example zero-shot episode on held-out absorbers, drawn independently of the 20 evaluation episodes; each of the four rows corresponds to one matched endmember slot. Left column: generated endmember (red) overlaid on the ground-truth absorber spectrum (blue), with the spectral similarity in the panel title. Centre column: predicted versus true concentrations across the 50 mixtures, with the coefficient of determination. Right column: histograms of the true and predicted concentrations. Bottom: example input mixtures (solid) and their parameter-free linear reconstructions (dashed), offset vertically for clarity.}
    \label{im_unmixing_example}
\end{figure}

Table~\ref{tab_results} summarises the headline performance. On held-out absorbers never seen during training, the model achieves a 100\,\% endmember match rate, a mean spectral similarity of 0.969 to the ground-truth endmembers, and a reconstruction mean squared error of $9.0 \times 10^{-4}$ against the measured spectra and $8.2 \times 10^{-4}$ against the noise-free mixtures. In-distribution and zero-shot performance are statistically indistinguishable across all three metrics, confirming that the network has learned the process of unmixing rather than memorised specific spectra. The concentrations reach a coefficient of determination of $R^2 = 0.915 \pm 0.063$ zero-shot against $0.871 \pm 0.147$ in-distribution; the held-out pool is the more homogeneous of the two, since 70 test absorbers offer fewer difficult combinations than the 980 training absorbers, which accounts for both the higher mean and the narrower spread. For visual inspection, one additional zero-shot episode was drawn independently of the 20 evaluation episodes and is therefore not contained in the averages of table~\ref{tab_results} (figure~\ref{im_unmixing_example}); in this episode, the best-matched endmember reaches a similarity of 0.999 and the per-slot concentration coefficients of determination are $R^2 = 0.995$, $0.918$, $0.962$, and $0.958$, with residual spectral noise confined to flat regions of the weaker slots.

\begin{table*}[!htb]
    \centering
    \footnotesize\setlength{\tabcolsep}{3pt}
    \begin{tabular}{|l|c|c|c|}
        \hline
        Configuration & Match rate & Endmember sim. & Recon.\ MSE ($\times 10^{-4}$) \\
        \hline
        \multicolumn{4}{|c|}{\textit{In-distribution / zero-shot, average over 20 episodes each}} \\
        \hline
        Raw-loss early stopping            & 100\,\% / 100\,\% & 0.969 / 0.969 & 9.8 / 9.7 \\
        Smoothed early stopping            & 98.8\,\% / 100\,\% & 0.975 / 0.968 & \textbf{8.5 / 8.0} \\
        Smoothed + weight EMA (0.99)       & 100\,\% / 100\,\% & 0.961 / 0.970 & 11.9 / 8.3 \\
        \hline
    \end{tabular}
    \caption{Unmixing performance for the three stopping configurations of section~\ref{sec_training}. Smoothed early stopping improves the reconstruction error by approximately 15\,\% over the raw-loss criterion. An additional exponential moving average over the weights, anchored at the best smoothed checkpoint, yields no further gain and degrades the in-distribution reconstruction, so it is not used in the final configuration. The small differences in match rate between configurations lie within the episode-to-episode spread. The three rows come from one training series under identical conditions, so that the comparison between them is internally consistent. The released model, retrained from scratch with the selected configuration, reproduces the smoothed row at 100\,\% / 100\,\%, 0.962 / 0.969 and 8.7 / 9.0, again within the episode-to-episode spread; all results reported below refer to this model.
    }
    \label{tab_results}
\end{table*}

\subsection{Comparison with classical MCR-ALS}\label{sec_mcr_baseline}

Table~\ref{tab_mcr} places the amortized model next to the MCR-ALS baseline of section~\ref{sec_mcr_methods} on the same episodes. Both methods recover every constituent, at a match rate of 100\,\% on the held-out absorbers, and the recovered spectra agree closely with the ground truth in both cases, at a mean similarity of 0.969 for the network against 0.990 for MCR-ALS. On the two quantitative measures the classical method is ahead: its concentrations are more accurate, and its reconstruction error is lower. Part of the latter gap is an artefact of the metric rather than of the decomposition. With $NK + KL$ free parameters against $NL$ data points, a per-episode factorisation can absorb a share of the measurement noise, and the baseline does: its reconstruction error against the noisy input, $0.86 \times 10^{-4}$, lies below the noise variance of $1.0 \times 10^{-4}$, whereas its error against the noise-free mixture is $0.08 \times 10^{-4}$. The network reconstructs smoothly and does not follow the noise. Comparing both methods against the noise-free mixtures rather than the measured ones therefore isolates signal recovery from noise fitting, and the corresponding row of table~\ref{tab_mcr} is the fair one.

\begin{table*}[!htb]
    \centering
    \footnotesize\setlength{\tabcolsep}{3pt}
    \begin{tabular}{|l|c|c|c|}
        \hline
        \multirow{2}{*}{Metric (in-distribution / zero-shot)} & Amortized & \multicolumn{2}{c|}{MCR-ALS} \\
        \cline{3-4}
         & hypernetwork & 5 restarts & 1 restart \\
        \hline
        Endmember match rate & 100\,\% / 100\,\% & 100\,\% / 100\,\% & 100\,\% / 100\,\% \\
        Endmember similarity & 0.962 / 0.969 & 0.997 / 0.990 & 0.985 / 0.983 \\
        Reconstruction MSE vs.\ measured ($\times 10^{-4}$) & 8.7 / 9.0 & 0.83 / 0.86 & 0.83 / 0.86 \\
        Reconstruction MSE vs.\ noise-free ($\times 10^{-4}$) & 8.0 / 8.2 & 0.09 / 0.08 & 0.08 / 0.08 \\
        Concentration $R^2$ & 0.871 / 0.915 & 0.933 / 0.926 & 0.695 / 0.786 \\
        Lack of fit & -- & 3.05\,\% / 2.85\,\% & 3.06\,\% / 2.85\,\% \\
        Episodes not converged & -- & 0 / 0 & 3 / 3 \\
        Solver iterations per episode & 1 forward pass & $5\times$; 132 / 143 & 215 / 235 \\
        Wall-clock per episode & 85\,ms & 8.6\,s / 8.5\,s & 2.0\,s / 2.2\,s \\
        \hline
    \end{tabular}
    \caption{Amortized unmixing against classical MCR-ALS on identical episodes of $N = 50$ mixtures, averaged over 20 episodes per pool. The classical method is run both with five restarts, the solution being selected by lack of fit, and with the single pure-variable start that a default application would use. Reducing the restarts leaves the reconstruction error and the lack of fit unchanged while the concentration accuracy collapses, which shows that the residual does not determine the decomposition. For MCR-ALS the distinction between in-distribution and zero-shot carries no meaning, since the method does not train; the two entries differ only in the absorber pool from which the episodes are drawn, and their agreement is independent evidence that the held-out pool is no easier than the training pool.
    Iteration counts are implementation independent and are therefore the primary measure of solver cost; the wall-clock times are indicative and refer to the hardware stated in section~\ref{sec_training}. The forward pass of the network is timed as a median over the evaluation episodes, excluding the first episode, whose measurement contains the one-off graph compilation. For five restarts, the iteration count refers to the start selected by lack of fit.
    }
    \label{tab_mcr}
\end{table*}

The example episode of figure~\ref{im_unmixing_example} shows where the remaining difference lies, since the baseline was applied to the very same episode. The generated endmembers of the network carry more residual high-frequency structure on their flat regions than the resolved spectra of MCR-ALS. Quantified as the standard deviation of the second difference of the max-normalised spectra, a measure that responds to point-to-point roughness and ignores the smooth absorption features themselves, the ground-truth absorbers of this episode reach 0.0076, MCR-ALS 0.0129 and the network 0.0241, so the excess over the ground truth is three times larger for the amortized model than for the classical solver. Both methods place spurious features at the same spectral positions, namely where the remaining constituents absorb, so this residual is cross-talk between components rather than random error, and it is stronger in the amortized model. The concentration accuracy follows this ordering: on the same four constituents the network reaches coefficients of determination of 0.918, 0.995, 0.962 and 0.958 against 0.998, 1.000, 0.986 and 1.000 for MCR-ALS.

The deviation of the network is scatter rather than bias. Regressing predicted on true concentrations for every matched slot of the 20 zero-shot episodes yields a mean slope of $0.96 \pm 0.10$ with a median of 0.99, and 57\,\% of the slots fall below unity, which is indistinguishable from an even split; a concentration head that shrank its predictions towards the conditional mean, as a squared-error regression estimator is expected to do, would show slopes consistently below unity instead. Replacing the learned abundances by an exact non-negative least-squares fit against the generated endmembers at inference time separates the two candidate causes. This step halves the reconstruction error, from $9.0 \times 10^{-4}$ to $4.6 \times 10^{-4}$ zero-shot, and therefore does recover the part of the residual that an inexact abundance estimate accounts for, but it leaves the concentration accuracy essentially untouched, at $R^2 = 0.929$ against 0.915. The abundances are consequently not the limiting quantity: the least-squares step solves exactly against the spectra it is given, so the residual structure on those spectra propagates directly into the concentrations and sets the accuracy floor. What separates the amortized model from the classical solver on this benchmark is the fidelity of the generated endmembers, and an appended abundance step improves the fit without closing that gap.

How much of the accuracy of the baseline depends on the restarts is shown by the third column of table~\ref{tab_mcr}, which runs MCR-ALS from the single pure-variable start that a default application would use. The reconstruction error is unchanged to the reported precision and the lack of fit changes by at most 0.01 percentage points, and every constituent is still matched at a similarity of 0.983, yet the concentration accuracy falls from $R^2 = 0.926$ to $0.786$ on the held-out pool and from $0.933$ to $0.695$ in distribution, and three of the twenty episodes no longer converge within 500 iterations. Solutions that explain the measurements equally well therefore differ substantially in the abundances they assign, which is the rotational ambiguity of curve resolution~\cite{abdollahi2011uniqueness}, the classical form of the unidentifiability discussed in section~\ref{sec_supervision}: the residual is invariant under an invertible recombination of the components, so it cannot by itself select the correct decomposition among the family of equally good fits. Selecting among restarts by lack of fit recovers much of the accuracy, but it does so on a criterion that is only weakly informative about the quantity of interest, which is why the five restarts are needed and why their outcome varies. The network faces the same degeneracy and resolves it differently, through the endmember anchor supplied during training, after which no per-episode selection is required at all.

The two methods fail in complementary ways, which suggests combining them. The network needs no starting point but generates spectra with residual cross-talk, whereas MCR-ALS refines spectra close to the noise level but can settle on a wrong decomposition. Table~\ref{tab_hybrid} therefore adds a hybrid in which MCR-ALS is run once, started from the endmembers generated by the network, under the constraints and stopping criterion of section~\ref{sec_mcr_methods}. Because the quantity of interest is the rate of failed decompositions, this comparison uses 200 episodes per pool, ten times the sample of table~\ref{tab_mcr}. With five restarts, 23 of the 200 zero-shot episodes end with a concentration accuracy below $R^2 = 0.9$, against 4 for the hybrid. An exact McNemar test on the paired outcomes gives $p = 1.6 \times 10^{-4}$ zero-shot and $p = 1.1 \times 10^{-4}$ in distribution. The median accuracy rises from 0.991 to 0.998, while the hybrid needs 1.1\,s per episode against 7.9\,s for the five restarts. In the episodes in which the five restarts fail, the selected solution reconstructs the measurements as well as the hybrid solution, with a median relative difference in reconstruction error of $-0.02$\,\%. These failures are therefore invisible to the lack of fit, and selecting among more restarts by the residual would not remove them. Started from the ground-truth spectra, the same solver reaches $R^2 = 0.999$ without a single failure, which bounds what any initialisation can achieve. The hybrid closes about two thirds of the gap in mean accuracy between the five restarts and this bound. The network thus makes the choice among equally good fits that the residual cannot make, and the classical solver supplies the precision that the generated spectra lack.

\begin{table*}[!htb]
    \centering
    \footnotesize\setlength{\tabcolsep}{2pt}
    \begin{tabular}{|l|c|c|c|c|}
        \hline
        \multirow{2}{*}{\shortstack[l]{Metric (in-distribution\\/ zero-shot)}} & Amortized & \multicolumn{3}{c|}{MCR-ALS} \\
        \cline{3-5}
         & hypernetwork & 5 restarts & \shortstack{started from\\network} & \shortstack{started from\\ground truth} \\
        \hline
        Endmember similarity & 0.971 / 0.969 & 0.994 / 0.994 & 0.998 / 0.998 & $>0.999$ / $>0.999$ \\
        Concentration $R^2$: mean & 0.906 / 0.901 & 0.951 / 0.954 & 0.987 / 0.984 & 0.999 / 0.999 \\
        \quad median & 0.925 / 0.928 & 0.995 / 0.991 & 0.998 / 0.998 & 1.000 / 1.000 \\
        \quad 10th percentile & 0.826 / 0.795 & 0.873 / 0.885 & 0.974 / 0.971 & 0.999 / 0.999 \\
        \quad minimum & 0.39 / 0.09 & 0.11 / $-0.27$ & 0.63 / 0.37 & 0.99 / 0.99 \\
        Episodes with $R^2 < 0.9$ & 64 / 60 & 28 / 23 & 6 / 4 & 0 / 0 \\
        Iterations, selected run & 1 forward pass & 148 / 144 & 128 / 131 & 85 / 93 \\
        Wall-clock per episode & 85\,ms & 8.1\,s / 7.9\,s & 1.1\,s / 1.1\,s & -- \\
        \hline
    \end{tabular}
    \caption{Network-initialised MCR-ALS, evaluated on 200 episodes of $N = 50$ mixtures per pool so that failure rates can be resolved. Episodes with $R^2 < 0.9$ are counted out of these 200. The hybrid runs MCR-ALS once, started from the endmembers generated by the network; the time stated for it excludes the 85\,ms forward pass. The start from the ground-truth spectra is not a usable method but an upper bound for any initialisation. The episodes differ from those of table~\ref{tab_mcr}, so the means of the first two columns deviate from it within the scatter of the 20-episode sample.}
    \label{tab_hybrid}
\end{table*}

Read together, the comparison characterises what amortization costs and what it buys. MCR-ALS solves a separate optimisation problem for every set of spectra, iterating to convergence from a starting point that determines which local optimum is reached; across the twenty episodes the winning initialisation alternated unpredictably between the three families of starting points, which is why five restarts are used. The amortized model returns its decomposition in a single deterministic forward pass, with no initialisation, no convergence criterion, no restarts and no per-problem configuration, having paid the cost of the optimisation once during training. The difference in solver cost is structural rather than a matter of implementation or hardware: the alternating scheme requires on average 235 iterations to converge and up to the cap of 500, each iteration solving $N + L = 650$ non-negative least-squares problems and each depending on the result of the previous one, so that the iterations cannot be executed concurrently even though the subproblems within one of them can. The subproblems are moreover active-set solves whose branching depends on the data, which is the pattern least suited to parallel hardware, whereas the forward pass of the network is a fixed sequence of dense operations without data-dependent control flow. Comparing the two on the hardware each is suited to, a graphics processor for the network and a general-purpose processor for the classical solver, is therefore the meaningful comparison, and the iteration counts in table~\ref{tab_mcr} state the same conclusion independently of any implementation. The accuracy it forfeits in exchange is quantified above. It is scatter rather than bias and stems from residual cross-talk on the generated endmembers, a known cause with a concrete remedy discussed in section~\ref{sec_discussion}.

\subsection{Learned concentration head versus analytical least-squares solver}\label{sec_ls_ablation}

To isolate the contribution of the learned concentration head, a control architecture was constructed that is identical in every respect (encoder, set attention, cross-attention unmixer, loss schedule, sorted matching) except that the concentration matrix is computed by an analytical least-squares solve with Tikhonov-regularised Gram matrix (regularisation $10^{-2}$). The implicit differentiation through the linear solve required a halved learning rate ($2 \times 10^{-4}$) for stability.

The learned head improves endmember refinement by roughly two orders of magnitude: the control plateaus at an endmember loss of approximately 0.08, against approximately 0.001 for the hypernetwork, under identical anchor supervision. The explanation, that the analytical solver compensates endmember errors through the concentrations and thereby removes the gradient pressure on the endmembers, was tested directly by applying a stop-gradient to the concentration matrix in the reconstruction path. As expected, the reconstruction loss roughly doubles (from 0.0074 to 0.016), because the concentrations can no longer compensate; the endmember loss, however, does not improve. The deficit therefore does not arise from the compensation path but from the optimisation behaviour of the linear solve itself, whose implicit gradients on the endmembers are weak and unstable. This result argues for fully learned inference paths in hypernetwork decoders even where exact analytical alternatives exist.

\subsection{Supervision study: the endmember anchor is permanent}\label{sec_supervision}

During development, anchor schedules that ramp the endmember supervision down to zero were compared against the permanently active anchor of table~\ref{tab_training}; every ramp-down variant degraded match rate and endmember quality, and the permanent anchor performed best throughout. The network requires the anchor throughout training: without an external reference, the combination of slot symmetry and the trivial-reconstruction solution space leaves no reliable training path to clean, semantically correct endmembers. The reconstruction loss alone even mildly prefers noisy endmembers, since on noisy inputs the reconstruction error has a floor at the noise variance and noisy endmembers relax the accuracy demand on the concentrations.

This requirement has a precise theoretical reading. The reconstruction objective alone is invariant under any invertible linear recombination of the $K$ latent components: replacing the endmembers $S$ by $MS$ and the concentrations $C$ by $CM^{-1}$, for any invertible matrix $M$, leaves every reconstruction $CS$ unchanged. Reconstruction therefore identifies only the $K$-dimensional subspace that the endmembers span, the manifold on which the mixtures lie, and not the individual endmember spectra within it. In multivariate curve resolution, the same degeneracy has been known since the work of Lawton and Sylvestre~\cite{lawton1971self} as rotational ambiguity, and the set of factor pairs that fit the data equally well is described as the area of feasible solutions~\cite{abdollahi2011uniqueness}. Non-negativity of both factors, which the network enforces through rectified endmembers and softplus concentrations, restricts the admissible matrices $M$ to this area but does not in general reduce it to a single solution~\cite{golshan2016review}. Uniqueness requires additional structure in the data, such as selective regions or local rank conditions~\cite{tauler1995selectivity}.This is the unidentifiability of unsupervised latent-variable models, established as a fundamental impossibility result for unsupervised disentanglement by Locatello et al.~\cite{locatello2019challenging} and analysed for non-linear independent component analysis and variational autoencoders by Hyv{\"a}rinen et al.~\cite{hyvarinen2023nonlinear}: an autoencoder trained on reconstruction alone behaves as a non-linear principal component analysis, recovering the low-dimensional manifold but not its components individually, and no reconstruction-based regulariser resolves this ambiguity in general. The failure of the diversity and sparsity penalties in table~\ref{tab_loss_ablation}, which are exactly attempts to impose an independence- or sparsity-based identifiability constraint, is the empirical face of this result. Identifiability is restored instead by side information, the auxiliary signal on which identifiable variants of non-linear ICA condition their latents; the endmember anchor plays exactly this role here, supplying during training the external reference that selects the true endmembers out of the family of reconstruction-equivalent solutions. The permanence of the anchor is therefore not an idiosyncrasy of this architecture but a structural consequence: without an identifiability-restoring signal the unmixing problem is degenerate under invertible recombination of the components, and reconstruction cannot break that degeneracy.

\subsection{Discussion}\label{sec_discussion}

It is worth being precise about what the permanent anchor constrains and what it does not. The supervision it requires is confined to training, where the anchor compares generated endmembers against ground-truth spectra that synthetic data provide for free. At inference the model uses no supervision whatsoever, and the zero-shot results are the direct evidence that it recovers absorbers it has never seen: generalisation to unknown spectra is precisely what the method delivers, so the anchor does not restrict deployment on novel constituents. What the anchor does rule out is a fully self-supervised variant that would learn to unmix from reconstruction alone, without endmember labels at any stage; the reconstruction objective by itself admits trivial solutions with semantically meaningless endmembers (section~\ref{sec_supervision}), so an endmember-level signal during training is indispensable. This is a non-issue when training on synthetic data, and becomes relevant only if one wished to train or adapt the model directly on real measurements that lack ground truth, for which pre-training on synthetic data and transferring the learned endmember priors, or anchoring on surrogate spectra drawn from spectral databases, are the natural routes. Framed as a result rather than a caveat, the supervision study answers exactly how much supervision amortized unmixing requires: endmember supervision during training, and none at inference.

The failure of SlotAttention~\cite{locatello2020object} in this setting is instructive. Its competitive softmax over slots, designed for object discovery in images where each pixel belongs to one object, runs contrary to the mixing problem, where every spectral point carries contributions from all constituents simultaneously. Replacing the competitive normalisation by cross-attention with the softmax over the spectra axis resolved this mismatch. More generally, three mechanisms were identified that prevent symmetry breaking between identically initialised slots: the gradient of the cosine similarity vanishes exactly at coinciding vectors, so that diversity penalties are ineffective precisely where they are needed; repeated recurrent updates against the same keys homogenise the queries, which motivates the single refinement iteration; and greedy matching propagates symmetric gradients to identical slots, which motivates sorted matching. These lessons apply to any slot-based decomposition architecture.

A further design lesson is that less loss pressure is better for this architecture. Every auxiliary regulariser tested (table~\ref{tab_loss_ablation}) either degraded the results or was ineffective, and the final two-term loss is also the best-performing one. The quantities that the auxiliary terms were meant to enforce, diverse, smooth, and sparse solutions, all emerge from the combination of the anchor, sorted matching, and the architecture itself.

The comparison with MCR-ALS in section~\ref{sec_mcr_baseline} deserves to be read as a characterisation of amortization rather than as a contest, because the two methods are not solving the same computational problem. The classical method optimises each set of spectra individually and is therefore free to reach the best factorisation that the data admit, at the price of iterating to convergence from a starting point that decides which local optimum is found. The amortized model pays that optimisation cost once, during training, and thereafter returns a decomposition in a single deterministic forward pass. That a per-instance optimiser outperforms an amortized predictor on accuracy is the expected direction of this trade-off, since the amortized model must commit to one set of weights that serves all episodes rather than tuning itself to the one at hand~\cite{gershman2014amortized}, and the useful question is not which is more accurate but how large the gap is and what causes it. Here the gap is small in the recovered spectra, where both methods identify every constituent and the similarities differ by less than three percent, and it is largest in the concentrations. The obvious remedy is to keep the generated spectra and solve for the abundances classically, by a single non-negative least-squares fit at inference time, which sits outside the training graph and therefore does not reintroduce the weak and unstable gradients that made an in-training least-squares solver fail (section~\ref{sec_ls_ablation}). Measured rather than assumed, this abundance step halves the reconstruction error but leaves the abundance accuracy where it was, which rules out the learned abundance head as the binding constraint and identifies the residual structure on the generated endmembers as the quantity that limits both. The direction for the next iteration of the architecture is therefore not a better abundance stage but cleaner generated spectra, for instance through a decoder that is constrained to smooth endmembers or through an anchor loss weighted towards the flat regions where the cross-talk appears. Until then, the spectra can be cleaned after the network: a single MCR-ALS run started from them raises the median zero-shot concentration accuracy to 0.998 and cuts failed decompositions from 23 to 4 in 200 episodes (table~\ref{tab_hybrid}). Neural networks have assisted curve resolution before by supplying component numbers and elution regions to the classical solver~\cite{fan2022deepresolution2}; here, the network supplies the spectra themselves. The present comparison also measures a method refined over three decades against a first realisation of this one.

A natural objection to a purely synthetic study is that the model might exploit idiosyncrasies of the data generator rather than learn a transferable unmixing procedure. The composition of the absorber library is the direct counterargument. The library is not a model of one chemical system but a deliberately broad sample of spectral morphology space: single narrow lines, structured multi-peak bands, broad featureless absorbers, and composite spectra with baselines coexist in the same pool, and the random train/test split places all four morphology classes in the held-out set. Zero-shot generalisation is therefore demonstrated across the very shape categories that distinguish, for example, a Raman line from a haemoglobin band from a broadband ink, not merely between parameter variations of a single template. The fact that in-distribution and zero-shot performance coincide (table~\ref{tab_results}) shows that the model has abstracted the unmixing operation from the spectral shapes it is applied to, which is precisely the property that a fixed-decoder autoencoder cannot have. This reading depends on the held-out pool being no easier than the training pool, and the classical baseline settles that question without reference to the network: MCR-ALS, which does not train and therefore cannot distinguish the two pools, resolves them to within 0.007 in similarity and 0.007 in concentration accuracy (table~\ref{tab_mcr}), so the two sets of episodes are of equal difficulty and the coincidence of the two network columns is a generalisation result rather than an artefact of an undemanding test split. What the synthetic setting does \emph{not} cover is the forward model: the mixtures studied here are linear, whereas integrating sphere measurements of turbid media encode their constituents through the non-linear radiative transfer equation. The remaining gap to real measurements is thus not spectral diversity but forward-model realism, which narrows the open transfer question to a well-defined problem: combining the amortized decoder introduced here with a non-linear measurement model, or applying it after a conventional optical-property reconstruction has linearised the problem.

A deliberate simplification of the present study is the fixed number of components $K$, adopted to isolate the amortization question from component-count inference. The architecture already carries the seed of a variable-count extension: the per-mixture sparsification of the training concentrations teaches the concentration head to assign exact zeros, so that an individual sample need not contain every endmember. Lifting the restriction to a globally fixed $K$, a question addressed in the classical unmixing literature by dedicated model-order selection and, more recently, by autoencoders that estimate the number of endmembers jointly with the unmixing~\cite{alshahrani2025numberestimation}, would extend this from per-sample to per-episode sparsity, in which an entire endmember slot stays unused across all spectra of an episode. A natural mechanism is a learned gate per slot, $g_k = \sigma(\mathrm{linear}(s_k))$, trained with a sparsity penalty that drives unused slots to zero and with the endmember anchor masked for inactive slots. This would remove the last remaining piece of prior knowledge, the number of constituents, from the amortized setting.

\section{Conclusion}

This work has introduced an amortized spectral unmixing framework in which a hypernetwork generates the decoder weights, namely the endmember spectra, from the input data at inference time, removing the binding of unmixing autoencoders to the constituents of their training set. Trained episodically on synthetic mixtures from a morphologically diverse absorber library, the model generalises zero-shot to absorbers never seen during training with a 100\,\% match rate, a mean endmember similarity of 0.97, and a reconstruction error indistinguishable from its in-distribution performance; the generalisation claim spans the full range from narrow lines to broad featureless absorbers rather than a single absorber family. A learned concentration head proved decisively superior to an embedded analytical least-squares solver, and a permanent endmember anchor loss was shown to be a structural requirement rather than a training aid. Against multivariate curve resolution, the classical per-dataset solver for the same decomposition, the amortized model matches the constituent identification and stays within three percent of the recovered spectra while assigning less accurate abundances, a deficit that an appended classical abundance step does not close, which places it in the fidelity of the generated spectra rather than in the learned abundance head; in exchange it removes the initialisation dependence that obliges the classical solver to be restarted several times, since a single restart leaves its residual unchanged but degrades its abundances substantially. Used as the starting point of a single MCR-ALS run, the generated spectra combine both strengths and cut the rate of failed decompositions from 11.5\,\% to 2\,\% at one seventh of the computing time of five restarts. Together with the shift-invariant BiLT encoder, the hypernetwork decoder continues a progression towards calibration-free spectral analysis: no concentration labels, no instrument-specific recalibration, and now no retraining for unseen constituents.

\section*{Declaration of competing interest}
The author declares no known competing financial interests or personal relationships that could have appeared to influence the work reported in this paper.

\section*{Data availability}

The code, the trained model and the evaluation data will be made publicly available upon publication of the article.

\section*{Acknowledgements}

The author gratefully acknowledges funding of the Erlangen Graduate School in Advanced Optical Technologies (SAOT) by the Bavarian State Ministry for Science and Art.

The author would like to thank the German Research Foundation (DFG-Deutsche Forschungsgemeinschaft) for its support. This work was achieved in the context of the DFG-project "Hyperspektrale Tiefenrekonstruktion durch einen Iso-Punkt-Ansatz zum Verst\"andnis der Licht-Materie-Interaktion in tr\"uben Medien auf einer makroskopischen Skala." (project number 503621669).

\section*{Declaration of generative AI and AI-assisted technologies in the manuscript preparation process}
During the preparation of this work, the author used Claude (Anthropic) in order to draft and revise text sections, for language editing, and to write the TikZ code that draws the graphical abstract from the network outputs. After using this tool, the author reviewed and edited the content as needed and takes full responsibility for the content of the published article.

\bibliographystyle{elsarticle-num}
\bibliography{References}

@incollection{Messung_OP,
	title={Measurement of ex vivo and in vivo tissue optical properties: methods and theories},
	author={Kim, A and Wilson, BC},
	booktitle={Optical-Thermal Response of Laser-Irradiated Tissue},
	pages={267--319},
	year={2010},
	publisher={Springer}
}

@article{integration_sphere_precise2,
	title={Precise determination of the optical properties of turbid media using an optimized integrating sphere and advanced Monte Carlo simulations. Part 2: experiments},
	author={Bergmann, F and Foschum, F and Zuber, R and Kienle, A},
	journal={Applied optics},
	volume={59},
	number={10},
	pages={3216--3226},
	year={2020},
	publisher={Optical Society of America}
}

@article{integration_sphere_precise1,
	title={Precise determination of the optical properties of turbid media using an optimized integrating sphere and advanced Monte Carlo simulations. Part 1: theory},
	author={Foschum, F and Bergmann, F and Kienle, A},
	journal={Applied optics},
	volume={59},
	number={10},
	pages={3203--3215},
	year={2020},
	publisher={Optical Society of America}
}

@article{ivancivc2018efficient,
	title={Efficient estimation of subdiffusive optical parameters in real time from spatially resolved reflectance by artificial neural networks},
	author={Ivan{\v{c}}i{\v{c}}, Matic and Nagli{\v{c}}, Peter and Pernu{\v{s}}, Franjo and Likar, Bo{\v{s}}tjan and B{\"u}rmen, Miran},
	journal={Optics letters},
	volume={43},
	number={12},
	pages={2901--2904},
	year={2018},
	publisher={Optica Publishing Group}
}

@article{hokr2021machine,
	title={Machine learning estimation of tissue optical properties},
	author={Hokr, Brett H and Bixler, Joel N},
	journal={Scientific Reports},
	volume={11},
	number={1},
	pages={6561},
	year={2021},
	publisher={Nature Publishing Group UK London}
}

@article{nishimura2021determination,
	title={Determination of optical properties in double integrating sphere measurement by artificial neural network based method},
	author={Nishimura, Takahiro and Takai, Yusaku and Shimojo, Yu and Hazama, Hisanao and Awazu, Kunio},
	journal={Optical Review},
	volume={28},
	number={1},
	pages={42--47},
	year={2021},
	publisher={Springer}
}

@article{chen2023real,
	title={Real-time and accurate estimation ex vivo of four basic optical properties from thin tissue based on a cascade forward neural network},
	author={Chen, Haitao and Liu, Kaixian and Jiang, Yuxuan and Liu, Yafeng and Deng, Yong},
	journal={Biomedical Optics Express},
	volume={14},
	number={4},
	pages={1818--1832},
	year={2023},
	publisher={Optica Publishing Group}
}

@article{kingma2013auto,
	title={Auto-encoding variational bayes},
	author={Kingma, Diederik P and Welling, Max},
	journal={arXiv preprint arXiv:1312.6114},
	year={2013}
}

@inproceedings{gershman2014amortized,
	title={Amortized inference in probabilistic reasoning},
	author={Gershman, Samuel J and Goodman, Noah D},
	booktitle={Proceedings of the Annual Meeting of the Cognitive Science Society},
	volume={36},
	year={2014}
}

@misc{tensorflow2015_whitepaper,
	title={ {TensorFlow}: Large-Scale Machine Learning on Heterogeneous Systems},
	url={https://www.tensorflow.org/},
	note={Software available from tensorflow.org},
	author={
	M~Abadi and
	A~Agarwal and
	P~Barham and
	E~Brevdo and
	Z~Chen and
	C~Citro and
	GS~Corrado and
	A~Davis and
	J~Dean and
	M~Devin and
	S~Ghemawat and
	I~Goodfellow and
	A~Harp and
	G~Irving and
	M~Isard and
	Y Jia and
	R~Jozefowicz and
	L~Kaiser and
	M~Kudlur and
	J~Levenberg and
	D~Man\'{e} and
	R~Monga and
	S~Moore and
	D~Murray and
	C~Olah and
	M~Schuster and
	J~Shlens and
	B~Steiner and
	I~Sutskever and
	K~Talwar and
	P~Tucker and
	V~Vanhoucke and
	V~Vasudevan and
	F~Vi\'{e}gas and
	O~Vinyals and
	P~Warden and
	M~Wattenberg and
	M~Wicke and
	Y~Yu and
	X~Zheng},
	year={2015},
}

@inproceedings{ni24,
author = {Dongqin Ni and Niklas Karmann and Martin Hohmann},
title = {{Automatic reconstruction and separation of each constituent’s absorption and scattering properties using a customized autoencoder neural network}},
volume = {13010},
booktitle = {Tissue Optics and Photonics III},
editor = {Valery V. Tuchin and Walter C. P. M. Blondel and Zeev Zalevsky},
organization = {International Society for Optics and Photonics},
publisher = {SPIE},
pages = {130100H},
year = {2024},
doi = {10.1117/12.3021547},
URL = {https://doi.org/10.1117/12.3021547}
}

@article{ni2024reconstruction,
	title={Reconstruction of Optical Properties in Turbid Media: Omitting the Need of the Collimated Transmission for an Integrating Sphere Setup},
	author={Ni, Dongqin and Karmann, Niklas and Hohmann, Martin},
	journal={Sensors},
	volume={24},
	number={15},
	pages={4807},
	year={2024},
	publisher={MDPI}
}

@article{palsson2018hyperspectral,
  title={Hyperspectral unmixing using a neural network autoencoder},
  author={Palsson, Burkni and Sigurdsson, Jakob and Sveinsson, Johannes R and Ulfarsson, Magnus O},
  journal={IEEE Access},
  volume={6},
  pages={25646--25656},
  year={2018},
  publisher={IEEE}
}

@article{hong2021interpretable,
  title={Interpretable hyperspectral artificial intelligence: When nonconvex modeling meets hyperspectral remote sensing},
  author={Hong, Danfeng and He, Wei and Yokoya, Naoto and Yao, Jing and Gao, Lianru and Zhang, Liangpei and Chanussot, Jocelyn and Zhu, Xiaoxiang},
  journal={IEEE Geoscience and Remote Sensing Magazine},
  volume={9},
  number={2},
  pages={52--87},
  year={2021},
  publisher={IEEE}
}

@article{farrell1992use,
	title={The use of a neural network to determine tissue optical properties from spatially resolved diffuse reflectance measurements},
	author={Farrell, Thomas J and Wilson, Brian C and Patterson, Michael S},
	journal={Physics in medicine \& biology},
	volume={37},
	number={12},
	pages={2281},
	year={1992},
	publisher={IOP Publishing}
}

@article{ni2025automated,
	title={Automated spectral decomposition and reconstruction of optical properties using a mixed autoencoder approach},
	author={Ni, Dongqin and Amouroux, Marine and Blondel, Walter and Hohmann, Martin},
	journal={Journal of Biomedical Optics},
	volume={30},
	number={4},
	pages={047001},
	year={2025},
	publisher={SPIE},
	doi={10.1117/1.JBO.30.4.047001}
}

@article{georgiev2024hyperspectral,
	title={Hyperspectral unmixing for {Raman} spectroscopy via physics-constrained autoencoders},
	author={Georgiev, Dimitar and Fern{\'a}ndez-Galiana, {\'A}lvaro and Vilms Pedersen, Simon and Papadopoulos, Georgios and Xie, Ruoxiao and Stevens, Molly M. and Barahona, Mauricio},
	journal={Proceedings of the National Academy of Sciences},
	volume={121},
	number={45},
	pages={e2407439121},
	year={2024},
	publisher={National Academy of Sciences},
	doi={10.1073/pnas.2407439121}
}

@article{koyun2024ramanformer,
	title={{RamanFormer}: A Transformer-Based Quantification Approach for {Raman} Mixture Components},
	author={Koyun, Onur Can and Keser, Reyhan Kevser and \c{S}ahin, Safa Onur and Bulut, Damla and Yorulmaz, Mustafa and Y{\"u}cesoy, Veysel and T{\"o}reyin, Beh{\c{c}}et U\u{g}ur},
	journal={ACS Omega},
	volume={9},
	number={22},
	pages={23241--23251},
	year={2024},
	publisher={American Chemical Society},
	doi={10.1021/acsomega.3c09247}
}

@article{chatzidakis2019calibration,
	title={Towards calibration-invariant spectroscopy using deep learning},
	author={Chatzidakis, M. and Botton, G. A.},
	journal={Scientific Reports},
	volume={9},
	pages={2126},
	year={2019},
	publisher={Nature Publishing Group},
	doi={10.1038/s41598-019-38482-1}
}

@inproceedings{kingma2014adam,
	title={Adam: A Method for Stochastic Optimization},
	author={Kingma, Diederik P. and Ba, Jimmy},
	booktitle={3rd International Conference on Learning Representations ({ICLR} 2015)},
	address={San Diego, CA, USA},
	year={2015},
	url={https://arxiv.org/abs/1412.6980}
}

@article{pagnoni2024byte,
	title={Byte Latent Transformer: Patches Scale Better Than Tokens},
	author={Pagnoni, Artidoro and Pasunuru, Ram and Rodriguez, Pedro and Nguyen, John and Muller, Benjamin and Li, Margaret and Zhou, Chunting and Yu, Lili and Weston, Jason and Zettlemoyer, Luke and Ghosh, Gargi and Lewis, Mike and Holtzman, Ari and Iyer, Srinivasan},
	journal={arXiv preprint arXiv:2412.09871},
	year={2024},
	eprint={2412.09871},
	archivePrefix={arXiv},
	primaryClass={cs.CL},
	url={https://arxiv.org/abs/2412.09871}
}

@article{hohmann2026bilt,
  title={{Bin Latent Transformer (BiLT)}: A shift-invariant autoencoder for calibration-free spectral unmixing of turbid media},
  author={Hohmann, Martin},
  journal={arXiv preprint arXiv:2605.11829},
  year={2026},
  doi={10.48550/arXiv.2605.11829}
}

@inproceedings{ha2016hypernetworks,
  title={HyperNetworks},
  author={Ha, David and Dai, Andrew M. and Le, Quoc V.},
  booktitle={International Conference on Learning Representations (ICLR)},
  year={2017}
}

@article{hyvarinen2023nonlinear,
  title={Nonlinear independent component analysis for principled disentanglement in unsupervised deep learning},
  author={Hyv{\"a}rinen, Aapo and Khemakhem, Ilyes and Morioka, Hiroshi},
  journal={Patterns},
  volume={4},
  number={10},
  pages={100844},
  year={2023},
  publisher={Elsevier},
  doi={10.1016/j.patter.2023.100844}
}

@inproceedings{locatello2019challenging,
  title={Challenging common assumptions in the unsupervised learning of disentangled representations},
  author={Locatello, Francesco and Bauer, Stefan and Lucic, Mario and R{\"a}tsch, Gunnar and Gelly, Sylvain and Sch{\"o}lkopf, Bernhard and Bachem, Olivier},
  booktitle={International Conference on Machine Learning},
  pages={4114--4124},
  year={2019},
  organization={PMLR}
}

@inproceedings{locatello2020object,
  title={Object-centric learning with slot attention},
  author={Locatello, Francesco and Weissenborn, Dirk and Unterthiner, Thomas and Mahendran, Aravindh and Heigold, Georg and Uszkoreit, Jakob and Dosovitskiy, Alexey and Kipf, Thomas},
  booktitle={Advances in Neural Information Processing Systems},
  volume={33},
  pages={11525--11538},
  year={2020}
}

@inproceedings{zaheer2017deep,
  title={Deep sets},
  author={Zaheer, Manzil and Kottur, Satwik and Ravanbakhsh, Siamak and Poczos, Barnabas and Salakhutdinov, Ruslan and Smola, Alexander J},
  booktitle={Advances in Neural Information Processing Systems},
  volume={30},
  year={2017}
}

@inproceedings{lee2019set,
  title={Set transformer: A framework for attention-based permutation-invariant neural networks},
  author={Lee, Juho and Lee, Yoonho and Kim, Jungtaek and Kosiorek, Adam and Choi, Seungjin and Teh, Yee Whye},
  booktitle={International Conference on Machine Learning},
  pages={3744--3753},
  year={2019}
}

@inproceedings{garnelo2018conditional,
  title={Conditional Neural Processes},
  author={Garnelo, Marta and Rosenbaum, Dan and Maddison, Chris J. and Ramalho, Tiago and Saxton, David and Shanahan, Murray and Teh, Yee Whye and Rezende, Danilo J. and Eslami, S. M. Ali},
  booktitle={Proceedings of the 35th International Conference on Machine Learning (ICML)},
  pages={1704--1713},
  year={2018},
  eprint={1807.01613},
  archivePrefix={arXiv},
  primaryClass={cs.LG},
  url={https://arxiv.org/abs/1807.01613}
}

@article{garnelo2018neural,
  title={Neural Processes},
  author={Garnelo, Marta and Schwarz, Jonathan and Rosenbaum, Dan and Viola, Fabio and Rezende, Danilo J. and Eslami, S. M. Ali and Teh, Yee Whye},
  journal={arXiv preprint arXiv:1807.01622},
  year={2018},
  note={ICML 2018 Workshop on Theoretical Foundations and Applications of Deep Generative Models},
  url={https://arxiv.org/abs/1807.01622}
}

@inproceedings{nguyen2022transformer,
  title={Transformer Neural Processes: Uncertainty-Aware Meta Learning via Sequence Modeling},
  author={Nguyen, Tung and Grover, Aditya},
  booktitle={Proceedings of the 39th International Conference on Machine Learning (ICML)},
  pages={16569--16594},
  year={2022},
  eprint={2207.04179},
  archivePrefix={arXiv},
  primaryClass={cs.LG},
  url={https://arxiv.org/abs/2207.04179}
}

@article{hong2022egunet,
  title={Endmember-Guided Unmixing Network ({EGU-Net}): A General Deep Learning Framework for Self-Supervised Hyperspectral Unmixing},
  author={Hong, Danfeng and Gao, Lianru and Yao, Jing and Yokoya, Naoto and Chanussot, Jocelyn and Heiden, Uta and Zhang, Bing},
  journal={IEEE Transactions on Neural Networks and Learning Systems},
  volume={33},
  number={11},
  pages={6518--6531},
  year={2022},
  publisher={IEEE},
  doi={10.1109/TNNLS.2021.3082289}
}

@article{alshahrani2025numberestimation,
  title={Autoencoder-Based Hyperspectral Unmixing with Simultaneous Number-of-Endmembers Estimation},
  author={Alshahrani, Fatimah and Bchir, Ouiem and Ben Ismail, Mohamed Maher},
  journal={Sensors},
  volume={25},
  number={8},
  pages={2592},
  year={2025},
  publisher={MDPI},
  doi={10.3390/s25082592}
}

@article{jaumot2005graphical,
  title={A graphical user-friendly interface for {MCR-ALS}: a new tool for multivariate curve resolution in {MATLAB}},
  author={Jaumot, Joaquim and Gargallo, Raimundo and de Juan, Anna and Tauler, Rom{\`a}},
  journal={Chemometrics and Intelligent Laboratory Systems},
  volume={76},
  number={1},
  pages={101--110},
  year={2005},
  publisher={Elsevier},
  doi={10.1016/j.chemolab.2004.12.007}
}

@article{dejuan2006multivariate,
  title={Multivariate Curve Resolution ({MCR}) from 2000: Progress in Concepts and Applications},
  author={de Juan, Anna and Tauler, Roma},
  journal={Critical Reviews in Analytical Chemistry},
  volume={36},
  number={3-4},
  pages={163--176},
  year={2006},
  publisher={Taylor \& Francis},
  doi={10.1080/10408340600970005}
}

@article{windig1991interactive,
  title={Interactive self-modeling mixture analysis},
  author={Windig, Willem and Guilment, Jean},
  journal={Analytical Chemistry},
  volume={63},
  number={14},
  pages={1425--1432},
  year={1991},
  publisher={American Chemical Society},
  doi={10.1021/ac00014a016}
}

@book{lawson1995solving,
  title={Solving Least Squares Problems},
  author={Lawson, Charles L. and Hanson, Richard J.},
  year={1995},
  publisher={Society for Industrial and Applied Mathematics},
  address={Philadelphia, PA},
  isbn={9780898713565},
  doi={10.1137/1.9781611971217}
}

@article{lawton1971self,
  title={Self modeling curve resolution},
  author={Lawton, William H. and Sylvestre, Edward A.},
  journal={Technometrics},
  volume={13},
  number={3},
  pages={617--633},
  year={1971},
  doi={10.1080/00401706.1971.10488823}
}

@article{abdollahi2011uniqueness,
  title={Uniqueness and rotation ambiguities in multivariate curve resolution methods},
  author={Abdollahi, Hamid and Tauler, Rom{\`a}},
  journal={Chemometrics and Intelligent Laboratory Systems},
  volume={108},
  number={2},
  pages={100--111},
  year={2011},
  doi={10.1016/j.chemolab.2011.05.009}
}

@article{golshan2016review,
  title={A review of recent methods for the determination of ranges of feasible solutions resulting from soft modelling analyses of multivariate data},
  author={Golshan, Azadeh and Abdollahi, Hamid and Beyramysoltan, Samira and Maeder, Marcel and Neymeyr, Klaus and Rajk{\'o}, Robert and Sawall, Mathias and Tauler, Rom{\`a}},
  journal={Analytica Chimica Acta},
  volume={911},
  pages={1--13},
  year={2016},
  doi={10.1016/j.aca.2016.01.011}
}

@article{tauler1995selectivity,
  title={Selectivity, local rank, three-way data analysis and ambiguity in multivariate curve resolution},
  author={Tauler, Rom{\`a} and Smilde, Age and Kowalski, Bruce},
  journal={Journal of Chemometrics},
  volume={9},
  number={1},
  pages={31--58},
  year={1995},
  doi={10.1002/cem.1180090105}
}

@article{dejuan2021multivariate,
  title={Multivariate curve resolution: 50 years addressing the mixture analysis problem -- {A} review},
  author={de Juan, Anna and Tauler, Rom{\`a}},
  journal={Analytica Chimica Acta},
  volume={1145},
  pages={59--78},
  year={2021},
  doi={10.1016/j.aca.2020.10.051}
}

@article{wang2025pretraining,
  title={A pre-training enhanced deep learning framework for robust sparse unmixing in chemical imaging},
  author={Wang, Yue and Liu, Anqi and Tan, Lin and Sun, Jinyu and Zhang, Hailiang and Xie, Ting and Zhang, Zhimin and Lu, Hongmei},
  journal={Analytica Chimica Acta},
  volume={1374},
  pages={344524},
  year={2025},
  doi={10.1016/j.aca.2025.344524}
}

@article{fan2022deepresolution2,
  title={Fully automatic resolution of untargeted {GC-MS} data with deep learning assistance},
  author={Fan, Xiaqiong and Xu, Zhenbo and Zhang, Hailiang and Liu, Dabiao and Yang, Qiong and Tao, Qiaotao and Wen, Ming and Kang, Xiao and Zhang, Zhimin and Lu, Hongmei},
  journal={Talanta},
  volume={244},
  pages={123415},
  year={2022},
  doi={10.1016/j.talanta.2022.123415}
}

@article{li2026simulation,
  title={A simulation-driven deep learning approach for artifact-resistant {Raman} spectral unmixing},
  author={Li, Yunze and Hu, Jiaqi and Lai, Tianyu and Wang, Lilian and Shum, Perry Ping and Chen, Gina Jinna},
  journal={Analytical Chemistry},
  volume={98},
  number={44},
  pages={30132--30140},
  year={2026},
  doi={10.1021/acs.analchem.5c07805}
}

\end{document}